\documentclass{article}[15pt]      

\usepackage{amsmath,epsfig,color,calc,rotating,graphics}
\usepackage{ulem}
\usepackage{lineno}

\usepackage{float}

\usepackage{natbib}
\bibpunct{(}{)}{;}{a}{}{,}

\begin{document}

\title{
Cutoff point determination in imbalanced data by \\
the expanded-F objective function
\vspace{0.2in}
\author{
Wentian Li$^{1,2}$, Sicheng Qu$^3$, Yaning Yang$^3$ \\ 
{\small  1. Department of Applied Mathematics and Statistics, Stony Brook University, Stony Brook, NY, USA}\\
{\small  2. The Robert S. Boas Center for Genomics and Human Genetics}\\
{\small  The Feinstein Institutes for Medical Research, Northwell Health, Manhasset, NY, USA}\\
{\small  3. Department of Statistics and Finance, School of Management, University of Science and Technology of China, Hefei, China }\\
}
\date{ \today}      
}  
\maketitle                   
\markboth{\sl Li,Qu,Yang}{\sl Li,Qu,Yang}

\normalsize

\begin{center}
{\bf ABSTRACT}
\end{center}

The most commonly used cutoff point determination for a continuous variable 
is by finding the optimal point for Youden index, the mean of true-positive-rate 
and true-negative-rate. The Youden-index-based cutoff points ($c^*_Y$) suffer
from several problems for extremely imbalanced data, with rare diseases as
an important example: Youden index receives disproportionate contribution 
from false-positives over false-negatives, using $> c^*_Y$ does not 
properly predict the level of prevalence in the data, and the prediction
rates at $c^*_Y$ present an overly optimistic picture on the classifier 
performance than reality. We propose a new objection function to replace the 
Youden index: the mean of $F_1$-score for true positives and that for true 
negatives, which we call expanded-F. Using two unit-variance normal 
distributions with different means, we extensively study the
properties of cutoff points determined by the optimal expanded-F 
objective function ($c^*_F$). The $c^*_F$ increases with -$\log(\epsilon)$,
where $\epsilon \ll 1$ is the ratio of the number of positives and the number 
of negatives. Unlike Youden index, the two components of expanded-F
each has their own optimal point. The rule $> c^*_F$ does predict the prevalence 
correctly. Both the expanded-F, and $c^*_F$, are more robust than Youden
index,  and $c^*_Y$, with respect to uncertainty in distribution parameters.
These properties make expanded-F a favorable alternative to Youden index
for the determination of cutoff points in imbalanced data.

\large

\section*{Introduction}
\indent

Cutoff point determination (e.g., \citep{vermont}) is an important procedure in discretization of
continuous variables, risk forecasting, industry quality control, laboratory
testing, medical diagnosis, screening, and decision, among others.
The simplest set up of the problem is to assume two groups
of samples called positives (e.g. patients) and negatives (e.g.
healthy persons), each has its own distribution (e.g., normal, log-normal)
of an underlying continuous variable $x$. When a cutoff point $c$
is used, samples whose measurement $x$ is larger than $c$ is called positive,
and those less than $c$ is called negative. A choice of $c$ leads to
correctly predicted positives (true positives, TP), correctly predicted
negatives (true negatives, TN), and the counterparts are false positives (FP)
and false negatives (FN). An objective function of all these correct/incorrect
numbers, which depend on the cutoff $c$ itself, $O(c)$, is maximized to determine the optimal
cutoff point $c^*$, i.e., $c^*=argmax_c O(c)$.

The most popular objection function used in biostatistics is Youden index $J$, 
which is defined by the sum of TP normalized by the actual number of positives $N_p$,
and TN normalized by the number of negatives $N_n$, minus 1. We can change
the definition slightly by writing it as the mean of two normalized 
correct prediction counts, for convenience in comparing other objective functions
to be used later (the subscript $m$ refers to ``modified" or ``mean" to distinguish
from the original definition of $J$):
\begin{equation}
\label{eq-J}
J_m(c)=\frac{J(c)+1}{2} \equiv \frac{1}{2} 
 \left(  \frac{TP(c)}{N_p} +\frac{TN(c)}{N_n} \right)
\end{equation}

Youden index seems to be an ideal choice of balanced data when $N_n \approx N_p$,
but it has the following shortcomings for imbalanced data (e.g. $N_n \ll N_p$):

(1) If positive samples are rare, it puts more emphasis on false positives than
false negatives. Consider this example: $2J_m= 5/(5+FP) +10000/(10000+FN)$, a plus 
and minus of one count change of FP contributes much more to $J_m$ than a similar change in FN.
In many real life situations, FN such as missed cancer detection is actually more
important than the false alarm number FP.

(2) Using the $c^*$ determined by maximizing Youden index will inflate
the number of predicted positives. For example, if the positives follow
the normal distribution $\mathcal{N}(\mu=2,\sigma=1)$ and negatives
$\mathcal{N}(\mu=0,\sigma=1)$, and 10\% of all samples are positives;
the $c^*$=1 leads to a predicted 22.7\% positives, more than double the 
actual percentage 10\%.

(3) The positive prediction rate, $TP/N_p$, implied by the Youden index, at $c^*$, 
can be much more inflated than the rate if normalize by the number of 
positive calls, $TP/N_{p,call}$, where $N_{p,call}$=TP+FP.
In other words, a high true positive rate TP/$N_p$ may not translate to a
high positive predictive value $TP/N_{p,call}$, when the latter could be more
meaningful in practice.

There are various ways of regularizing the objection function by adding
an extra term to alleviate the above problems. For example, if we
want to reduce the gap between the predicted  and the actual 
proportion of positives, adding  a term $-|Prob(p)_{predicted}- Prob(p)_{actual}| $ 
to Youden index can help. The more straightforward solution, however,
is to simply change the normalization factors for TP and TN. For example,
using the called number of positives and negatives:
\begin{equation}
\label{eq-K}
K(c) \equiv \frac{1}{2}\left( \frac{TP(c)}{N_{p,call}(c)} + \frac{TN(c)}{N_{n,call}(c)}\right)
 =\frac{1}{2}\left( \frac{TP(c)}{TP(c)+FP(c)} + \frac{TN(c)}{TN(c)+FN(c)}\right)
\end{equation}
or the mean of the actual number of positives/negatives and the called positives/negatives:
\begin{eqnarray}
\label{eq-F}
F(c) &\equiv & \frac{1}{2}\left( \frac{TP(c)}{(N_p+N_{p,call}(c))/2} + 
 \frac{TN(c)}{(N_n+N_{n,call}(c))/2}\right)
\nonumber \\
&=& \frac{TP(c)}{2 TP(c)+FP(c)+FN(c)} +\frac{TN(c)}{ 2TN(c)+FP(c) +FN(c)}
\end{eqnarray}
The $K(c)$ in Eq.(\ref{eq-K}) may not reach the maximum in the interior of the 
parameter space.  Therefore it is not a good objective function 
for imbalanced data.  On the other hand, $F(c)$ shows several interesting 
properties that may be an alternative to Youden index for cutoff point 
determination in imbalanced data.

The first term in Eq.(\ref{eq-F}) is exactly the F$_1$-score
first proposed in information retrieval \citep{vanR}. 
$F$ is a Dice-S\o rensen coefficient \citep{dice} between the set of true positives
and called positives, as well as between true negatives and called negatives.
The use of $F_1$-score
is not without controversy, and one major criticism is that this measure
ignores TN \citep{christen}. By adding a second term involving TN
in Eq.(\ref{eq-F}), not only do we directly deal this issue, but also it comes
naturally as a comparable measure to the Youden index. To distinguish
our Eq.(\ref{eq-F}) with two terms, from the $F_1$ with one term
defined in the literature, we call Eq.(\ref{eq-F}) ``expanded-F-score".

In this paper, we explore the cutoff point determination by maximizing
the expanded-F-score, $c^*_F$ or simply $c^*$, in more detail. 
Many analytic solutions can be obtained
or approximated if both positives and negatives follow normal distributions
(but with different means). From these analytic results, we gain
more understanding on how and why the expanded-F-score-based cutoff
point works. For simplicity, we choose the two normal distributions
with the unit variance, and choose the mean of the first normal distribution
($f_0$)  to be 0. This leaves only one tuning parameter, the mean $\mu$ of 
the second normal distribution $f_1$. 

\begin{figure}[H]
\begin{center}
   \includegraphics[width=0.8\textwidth]{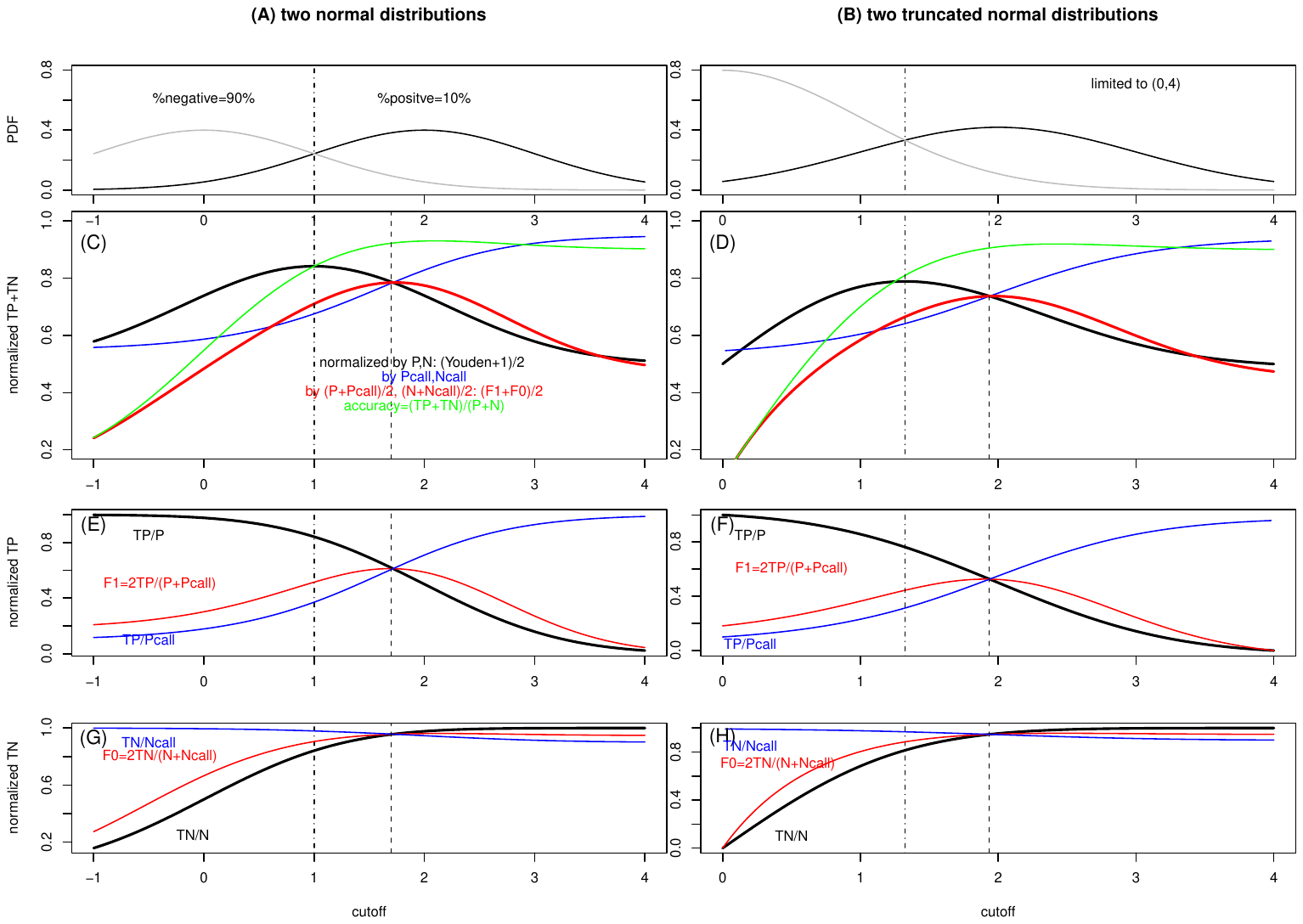}
\end{center}
\caption{
\label{fig1}
Two unit-variance normal distribution with mean=0 and mean=2, respectively.
The mean=2 normal distribution (positives) has a prevalence of 10\%, or $\epsilon=N_p/N_p=1/9$.
(A) Two pdf's;
(C) Different objective functions composed of a normalized TP (true positives)
and a normalized TN (true negatives): (black) 0.5(TP/$N_p+TN/N_n$ ),
(blue) 0.5( TP/$N_{p,call}$+ TN/$N_{n,call}$),
(red) TP/$N_p+N_{p,call}$ + TN/$N_n+N_{n,call}$. The green line combines TP and TN
and $N_p$ and $N_n$: (TP+TN)/($N_p+N_n$);
(E) The normalized TP term (multiplied by 2) in the above three normalization schemes
(black, red, blue);
(G) The normalized TN term (multiplied by 2) in the above three normalization schemes.
The (B)(D)(F)(H) are similar to (A)(C)(E)(G) using two truncated normal distributions
with mean=0 and mean=2.
}
\end{figure}

Fig.\ref{fig1} illustrates the premise of this work. The left column is the situation
when 90\% of the samples are generated by $f_0=\mathcal{N}(\mu=0,\sigma^2=1)$,
and 10\% from $f_1=\mathcal{N}(\mu=2,\sigma^2=1)$. The second row shows
several objection functions vs cutoff point: Youden $J_m$ (Eq.(\ref{eq-J}), in black),
the one normalized by $N_{p,call}$ and $N_{n,call}$ (Eq.(\ref{eq-K}), blue),
the expanded-F  (Eq.(\ref{eq-F}), red), and accuracy which does not distinguish
TP and TN (green). One can see that the peak position from expanded-F ($c^*_F$)
is higher than that from the Youden $J_m$ ($c^*_Y$). The third row of
Fig.\ref{fig1} shows the normalized TP as a function of $c$. The one normalized
by $N_p$ (black) moves in the opposite direction from the one normalized by
$N_{p,call}$ (blue), while TP normalized by ($N_p+N_{p,call}$/2), the first term 
in expanded-F, is a compromise between the two (red). The bottom row of Fig.\ref{fig1}
shows a qualitatively similar, though quantitatively different, trend for TN.
The right column of Fig.\ref{fig1} is the situation for truncated normal 
distributions ($c \in [0,4]$), everything else being equal. All observations
from the normal distribution model on the left column apply to the truncated
normal distribution model on the right column.

This paper is organized by the following: first, to simplify the writing of equations,
we introduce some notations to be used later. The Result section contains six subsections
with these findings:
(1) we have determined how the optimal cutoff point $c^*_F$ changes with the level of 
imbalance between positive and negative samples;
(2) we show that using $c^*_F$ achieves a better result in estimating the proportion
of positive samples than using $c^*_Y$;
(3) we highlight a key difference between expanded-F objective function and
Youden index object function, that for the former, each one of the two components
has its own interior optimal points, whereas for the latter, only the sum of
the two components has an interior optimal point;
(4) we attempt to replicate the area-under-curve (AUC) concept for the expanded-F
objective function, so performance over a range of parameter values can be determined;
(5) we have shown that an uncertainty in the parameter leads to a larger uncertainty
(variance) on Youden index than expanded-F, in the extreme imbalance limit;
and finally
(6) we also show that an uncertainty in the parameter leads to a larger uncertainty
in $c^*_Y$ (Youden index based cutoff point) than $c^*_F$ (expanded-F based
cutoff point).
The more involved mathematical derivations are presented in Appendices.

\section*{Notations}

\indent

Assuming normal distributions for both the positive and negative samples
is a common practice in obtaining analytic results for optimal cut-points
\citep{schi}. Suppose the normal probability density distribution (pdf)
$f_0(x)=\mathcal{N}(mean=0,\sigma=1)$ describes the
quantitative trait $x$ of the negative/healthy 
population, and $f_1(x)=\mathcal{N}(mean=\mu,\sigma=1)$
($\mu > 0$) describes that for the positive/diseased population, and 
$\Phi_0(x)=\int_{-\infty}^x f_0(t)dt$ and $\Phi_1=\int_{-\infty}^x f_1(t)dt$ 
are the corresponding cumulative distributions (cdf), $N_n$ and $N_p$ 
are the number of samples in negative and positive groups, we have:
\begin{eqnarray}
TP &=& N_p (1-\Phi_1) \nonumber \\
FN &=& N_p \Phi_1 \nonumber \\
TN &=& N_n \Phi_0 \nonumber \\
FP &=& N_n (1-\Phi_0) ,
\end{eqnarray}
Clearly, the derivative of cdf is pdf: $d\Phi_0/dx=f_0(x)$, $d\Phi_1/dx=f_1(x)$.

Since $f_0(x)$ and $\Phi_0(x)$ are just pdf and cdf of the standard normal distribution,
they can also be written as $f(x)$ and $\Phi(x)$, and $f_1=f(x-\mu)$
and $\Phi_1=\Phi(x-\mu)$.

We also use these notations to simplify formulations. The first is the
pdf ratio between $f_0$ and $f_1$; and the second is the ratio between
number of positives and the number of negatives.
\begin{eqnarray}
\label{eq-notation2}
r(c) &\equiv & \frac{f_0(c)}{f_1(c)}=\frac{e^{-c^2/2}}{e^{-(c-\mu)^2/2}}= e^{\frac{\mu^2}{2}-\mu c} \nonumber \\
\epsilon &\equiv& \frac{N_p}{N_n}
\end{eqnarray}
Note that the proportion of positives is $\epsilon/(\epsilon+1)$
and for rare (e.g.) diseases, $\epsilon \ll 1$.

\section*{Results}

\subsection*{Expanded-F-based optimal cutoff point increases with the
logarithm of an imbalance measure $\epsilon$}

\indent

The expanded-F-score in Eq.(\ref{eq-F}) can be rewritten using the notations of
$\Phi_0(c), \Phi_1(c)$ and $\epsilon$:
\begin{eqnarray} 
F(c) &=& \frac{N_p (1-\Phi_1(c))}{2N_p(1-\Phi_1(c))+N_n(1-\Phi_0(c))+N_p\Phi_1(c)}
+ \frac{N_n \Phi_0(c)}{2N_n \Phi_0(c)+ N_n(1-\Phi_0(c)) + N_p \Phi_1(c)}
 \nonumber \\
&=&
\frac{ \epsilon(1-\Phi_1)}{1+2\epsilon -(\epsilon \Phi_1+\Phi_0)} +
\frac{\Phi_0}{1+\epsilon \Phi_1+\Phi_0}
\end{eqnarray} 

The derivative of expanded-F objective function is:
\begin{eqnarray}
\label{eq-dFdc}
 \frac{dF(c)}{dc} &=&
-\frac{ \epsilon (1-\Phi_1) (-\epsilon f_1-f_0)}{ (1+2\epsilon -(\epsilon\Phi_1+\Phi_0))^2} 
+ \frac{- \epsilon f_1}{1+2\epsilon -(\epsilon \Phi_1+\Phi_0)}\nonumber \\
& & -\frac{\Phi_0 (\epsilon f_1 + f_0)}{(1+\epsilon \Phi_1+\Phi_0)^2} 
+ \frac{f_0}{1+\epsilon \Phi_1+\Phi_0}\nonumber \\
&=& \epsilon \frac{(1-\Phi_1) f_0 - (1-\Phi_0) f_1 - \epsilon f_1}{(1+2\epsilon -(\epsilon\Phi_1+\Phi_0))^2} 
+\frac{f_0 +\epsilon (f_0 \Phi_1 - f_1 \Phi_0)}{(1+\epsilon \Phi_1+\Phi_0)^2}  \nonumber \\
&=& \epsilon f_1 \frac{(1-\Phi_1) r - (1-\Phi_0)  - \epsilon }{(1+2\epsilon -(\epsilon\Phi_1+\Phi_0))^2}
+ f_1 \frac{r +\epsilon (r \Phi_1 -  \Phi_0)}{(1+\epsilon \Phi_1+\Phi_0)^2}
\end{eqnarray}
where the notations $f_1(c)$ and $r(c)$ are used.
We solve Eq.(\ref{eq-dFdc})=0 to find the optimal cutoff point $c^*$.
Let's call the first term in Eq.(\ref{eq-dFdc}) $F'_1(c)$
and the second term $F'_2(c)$.  From numerical simulations, we observe
that both $F'_1(c)$ and $F'_2(c)$ decrease with $c$, from $\infty$ at 
$c \rightarrow-\infty$ to a negative value at $c \rightarrow \infty$,
thus both cross zero. 
Furthermore, we can show that the slope of $F'_1(c)$ and
$F'_2(c)$ is always negative (Appendix \ref{Asec:threeC}), 
so they cross zero only once,
at $c_1$ and $c_2$ respectively, i.e., $F'_1(c_1)=0$
and $F'_2(c_2)=0$. The sum of $F'_1(c)$
and $F'_2(c)$ crosses zero at $c^*$, where $F'_1(c^*)= - F'_2(c^*)$.

We will show in Appendices that :
(1) $c_1 < c^* < c_2$, i.e., the zeros of the two terms in Eq.(\ref{eq-dFdc})
bracket the optimal cutoff point (Appendix \ref{Asec:threeC}); 
and (2) $\lim_{\epsilon \rightarrow 0} (c^*-c_1)=0$ (Appendix \ref{Asec:proof});
and (3) more specifically (Appendix \ref{Asec:estimate}),
\begin{equation}
\label{eq-twoc}
\lim_{\epsilon \rightarrow 0} (c^*-c_1) \sim 
\frac{c_1 r(c_1)}{4\mu^2} =
\frac{c_1}{4\mu^2} e^{\frac{\mu^2}{2}-\mu c_1} \rightarrow 0
\end{equation}
This means that using the zero of the first term, $c_1$, is enough to find 
the optimal cutoff point $c^*$ in the limit of extreme imbalance. 
This property makes it relatively easier to derive the trend of $c^*$ as 
a function of imbalance $\epsilon$.

In the following, we describe two attempts to estimate $c_1$
as a function of $\epsilon$.
In the first attempt, we focus on the range of $c$ near the
two peaks of the normal distribution, use the logistic/sigmoid function
to approximate the cdf of normal distribution:
\begin{equation}
\Phi_0(c) \approx \frac{1}{1+e^{-ac}}, \hspace{0.5in}
\Phi_1(c) \approx \frac{1}{1+e^{-a(c-\mu})}, \nonumber
\end{equation}
then
\begin{equation}
1-\Phi_0(c) \approx \frac{1}{1+e^{ac}}, \hspace{0.5in}
1-\Phi_1(c) \approx \frac{1}{1+e^{a(c-\mu})}, \nonumber 
\end{equation}
where $a \approx 1.702$ \citep{bowling} (for other approximation formula,
see, e.g., \citep{lipoth}). 
To set the first term of Eq.(\ref{eq-dFdc}) to zero, its numerator is zero, or
(as ignore the $1/(1+e^{ac_1})$ term, and assume $ 1 \approx e^{a(c_1-\mu)}$
as $c_1$ is close to $\mu$):
\begin{eqnarray}
0 &=& (1-\Phi_1(c_1)) r(c_1) - (1-\Phi_0(c_1)-\epsilon \nonumber \\
\epsilon  &\approx& \frac{e^{\mu^2/2-\mu c_1}}{1+e^{a(c_1-\mu)}} - \frac{1}{1+e^{ac_1}} 
\approx \frac{e^{\mu^2/2-\mu c_1}}{1+e^{a(c_1-\mu)}} 
\approx \frac{e^{\mu^2/2-\mu c_1}}{2e^{a(c_1-\mu)}}
\end{eqnarray}
Then,
\begin{eqnarray}
\label{eq-slope}
2 \epsilon e^{a(c_1-\mu)} &\approx& e^{\mu^2/2-\mu c_1} \nonumber \\
(a+\mu) c_1 &\approx & \frac{\mu^2}{2} +a\mu-\log(2)-\log(\epsilon) \nonumber \\
c_1 &\approx& \frac{-\log(\epsilon)+\mu^2/2+a\mu-\log(2)}{a+\mu}
\end{eqnarray}

In a second approach, we examine the range of $c$ in
the $\epsilon \rightarrow 0$ limit (thus $c_1 \rightarrow \infty$), 
and we use the first-order approximation
of Mills' ratio \citep{mills} (1-cdf)/pdf $\sim 1/x$ around $c=c_1$. Starting from the numerator
of the first term in Eq.(\ref{eq-dFdc}), also see Eq.(\ref{eq-mills})
and  Eq.(\ref{eq-H}) in Appendix \ref{Asec:mills}, we have:
\begin{eqnarray}
\label{eq-slope2}
\epsilon &\approx &
 f_0(c_1) \left( \frac{1}{c_1-\mu} - \frac{1}{c_1} \right) =\frac{f_0(c_1) \mu}{c_1(c_1-\mu)}
\approx \frac{f_0(c_1) \mu}{c_1^2} \nonumber \\
\epsilon c_1^2 &\approx& \mu \frac{e^{-\frac{c_1^2}{2}}}{\sqrt{2\pi}} \nonumber \\
\frac{c_1^2}{2} \approx
2\log(c_1) + \frac{c_1^2}{2} &\approx & \log(\mu)-\log{(2\pi)}/2-\log(\epsilon) \nonumber \\
c_1 &\approx & \sqrt{ 2\log(\mu)-\log{(2\pi)}-2\log (\epsilon)} 
= \sqrt{-2 \log \left(\frac{\sqrt{2\pi}}{\mu} \epsilon \right)}
\end{eqnarray}
We assume $c_1(c_1-\mu) \approx c_1^2$ and $2\log(c_1)+c_1^2/2 \approx c_1^2/2$
in the large $c_1$ limit which results from the small $\epsilon$ limit. Again,
since $c^*\approx c_1$ in this limit, Eq.(\ref{eq-slope2}) also applied to $c^*$.

\begin{figure}[H]
\begin{center}
   \includegraphics[width=0.7\textwidth]{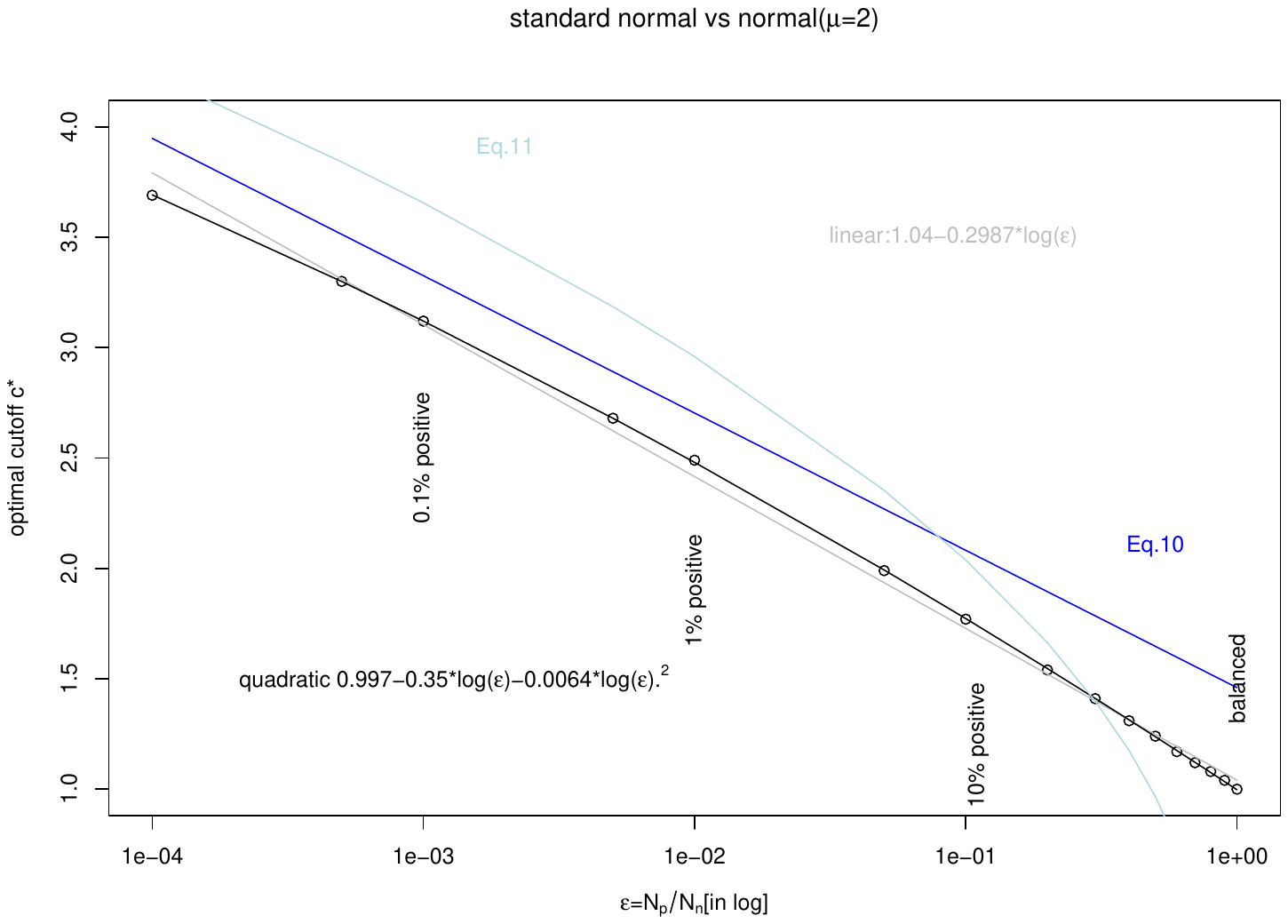}
\end{center}
\caption{
\label{fig2}
Numerically determined $c^*_F$ as a function of $\epsilon=N_p/N_n$
(in log-scale). Moving from right ($\epsilon=1$) to left ($\epsilon=10^{-4}$)
is the direction from balanced dataset to imbalanced one. 
The linear and quadratic regression $c^*_F \sim \log(\epsilon)$
and $c^*_F \sim \log(\epsilon) + [\log(\epsilon)]^2$ fitting lines
are in black and grey. The blue line represents the estimated trend
under approximation Eq.(\ref{eq-slope}) and the  lightblue line
is Eq.(\ref{eq-slope2}).
}
\end{figure}

Fig.\ref{fig2} shows the numerically determined $c^*$ as a function of
$\epsilon$, for the situation of $\mu=2$, where the x-axis ($=\epsilon$) is in log scale.
The predicted $c^*$ by Eq.(\ref{eq-slope}) and Eq.(\ref{eq-slope2}) are
shown in blue and lightblue. Even though both are over-estimation of
the true $c^*$, the slope of $c^*$ vs, $\log(\epsilon)$ is 
consistent with the observed values. For example, Eq.(\ref{eq-slope})
predicts a slope of $-1/(a+\mu) = -1/(1.7+2) \approx -0.27$, whereas
the linear regression for the data in Fig.\ref{fig2} (in grey) leads 
to a slope of $-0.2987$. Interestingly, a quadratic regression fits the data in
Fig.\ref{fig2} perfectly (in black). However, we do not expect the 
quadratic line to extrapolate to the $\epsilon \rightarrow \infty$ limit,
as $c^*$ would not bend back to a lower value in this limit.

\subsection*{Expanded-F-based optimal cutoff points predicts
the proportion of positives better than Youden-index-based cutoff point}

\indent

Youden-index-based cutoff point $c^*_Y$ is not affected by the imbalance 
of the data.  However, this feature is a double-edged sword: on one hand, 
this optimal cutoff point is more
stable regardless of what the prevalence of the minority group is; on the
other hand, classifying all samples with $x > c^*_Y$ would over-estimate
the positives, sometimes by a big margin. This over-estimation has practical
consequences in medical decisions. If we predict more healthy individuals as potential 
patients, or  much more patients as needing medical attention than necessary, 
the prediction somewhat loses its utility.

To measure how well the optimal cutoff $c^*$ (either $c^*_Y$ or $c^*_F$)
 matches the population prevalence of positives, we use the difference 
(gap) of the predicted and the actual percentage of positives:
\begin{eqnarray}
\label{eq-predP}
P_{actual}(+) &=& \frac{\epsilon}{\epsilon+1} \nonumber \\
P_{predicted}(+,c^*) &=& \frac{\epsilon}{\epsilon+1} (1-\Phi_1(c^*))
 + \frac{1}{\epsilon+1} (1-\Phi_0(c^*)) \nonumber \\
G &\equiv& P_{predicted} - P_{actual}
= \frac{1-\Phi_0(c^*) -\epsilon \Phi_1(c^*) }{\epsilon+1} 
\end{eqnarray}

\begin{figure}[H]
\begin{center}
   \includegraphics[width=0.7\textwidth]{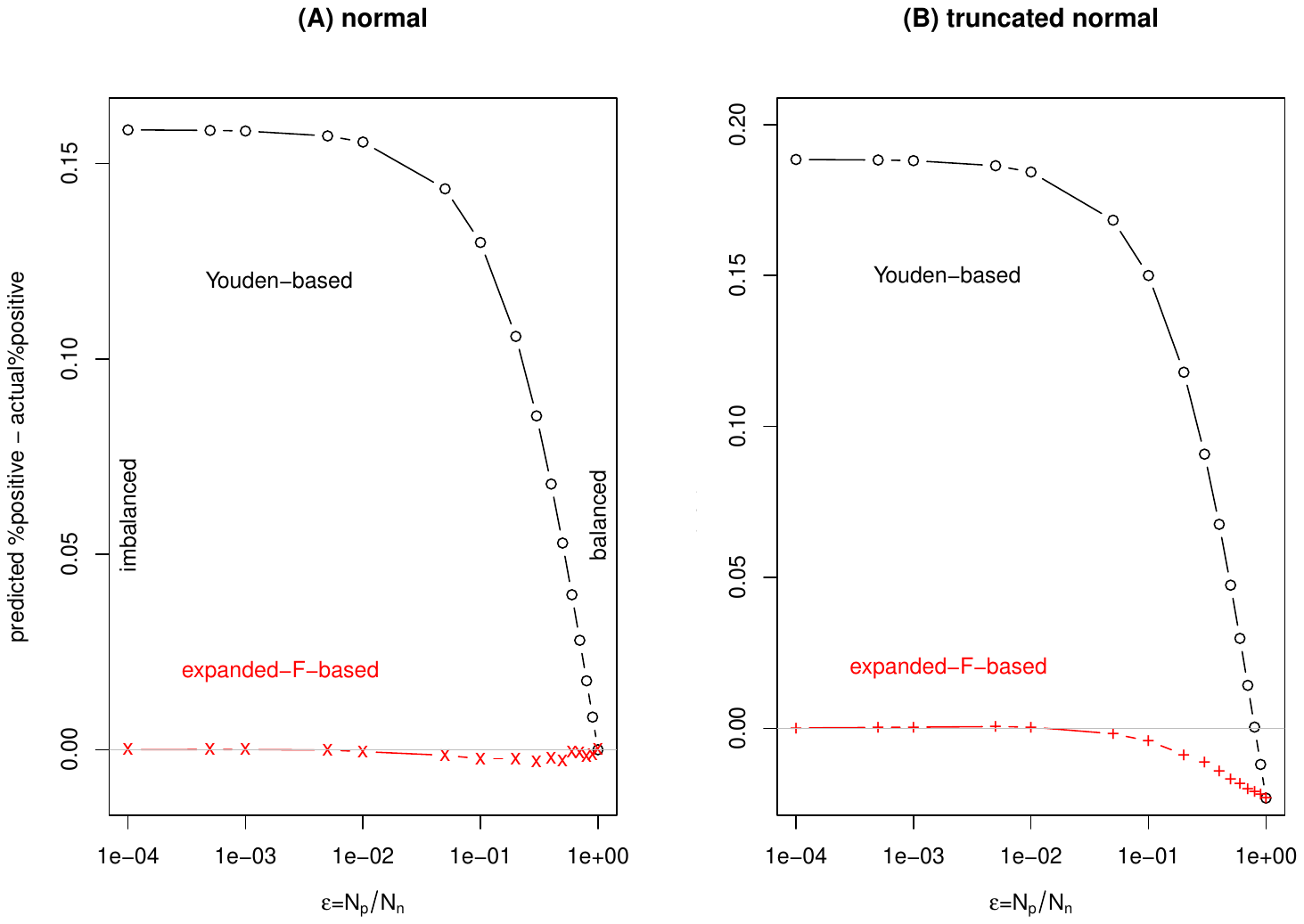}
\end{center}
\caption{
\label{fig3}
With a given cutoff point $c^*$, one can predict the proportion of positive samples 
for those $x > c^*$. This plot shows that Youden-index-based cutoff point $c^*_Y$
overestimates the proportion of positive samples (black dots), where the $y$-axis
is the difference between the predicted and the actual proportion of positives.
The expanded-F-based cutoff point ($c^*_F$) has a much smaller bias (red dots).
The $x$-axis is the measure of imbalance $\epsilon=N_p/N_n$ in log scale.
The right plot is the similar result for two truncated normal distributions.
}
\end{figure}

Fig.\ref{fig3}(A) shows $G$ as a function of imbalance $\epsilon$ for
both the Youden-based $c^*_Y$ (black) and expanded-F-based $c^*_F$ (red),
when the positives are generated by the shifted normal distribution
$\mathcal{N}(\mu=2,\sigma=1)$, and the negatives by the standard normal 
distribution $f_0$. It is clear that $c^*_T$
provides a more satisfactory outcome than $c^*_Y$.
When $\epsilon \rightarrow 0$, $P_{predicted,Y}(+)$ is completely
dominated by the distribution for negatives, and reached a plateau
of $1-\Phi_0(c^*_Y=1) $=0.1586.

Fig.\ref{fig3}(B) is similar to Fig.\ref{fig3}(A), but
for the situation when two normal distributions are replaced
by two truncated normal distributions. Again, $c^*_F$
splits the samples more consistent to the actual prevalence
than the Youden-index-based $c^*_Y$, which tends to over-predict the positive
rates.

\subsection*{Both normalized true positives and true negatives in
expanded-F-score have their own optimal points}

\indent

Youden index as well as  expanded-F score contain two terms, one for
(normalized) true positives and one for (normalized) true negatives.
One feature of expanded-F-score not shared with the Youden index
is that both terms have their own optimal points, whereas in Youden index,
both terms decrease or increase monotonically.
Although this feature has been mentioned in the first
subsection and Appendix \ref{Asec:threeC}, that $F'_1(c)$=0 has its own solution
at $c=c_1$, and $F'_2(c)=0$ has solution at $c=c_2$, it is an important
distinction between expanded-F score and Youden index that needs further examination.

To prove that each component in Youden's index is monotonic, we show that the 
derivatives of them are either strictly positive or negative.  First, for the 
true positive term in Eq.(\ref{eq-J}):
\begin{equation}
\frac{d}{dc} (1-\Phi_1(c))= -f_1(c) < 0
\end{equation}
which is always negative. The derivative of the true negative term in term in 
Eq.(\ref{eq-J}):
\begin{equation}
\frac{d}{dc} \Phi_0(c)= f_0(c) > 0
\end{equation}
is always positive. These trends are shown in the Fig.\ref{fig1}(E)
and  Fig.\ref{fig1}(G) in black lines. The cutoff point based on Youden
index does not maximize either the true positive term or the true negative
term. In fact, a cutoff as small as possible will maximize the true positive
term in Eq.(\ref{eq-J}), while a very large cutoff will maximize the
true negative term. The Youden-index-based $c^*_Y$ is a compromise of the two.

On the other hand, as derived  already in Appendix \ref{Asec:threeC}, 
the derivative of both the normalized true positive and the negative term in 
expanded-F-score, $F'_1(c)$ and $F'_2(c)$ in Eq.(\ref{eq-dFdc}), cross
zero at $c_1$ and $c_2$, only once, from positive to negative. It indicates that 
both terms have their own optimal points.

\begin{figure}[H]
\begin{center}
   \includegraphics[width=0.8\textwidth]{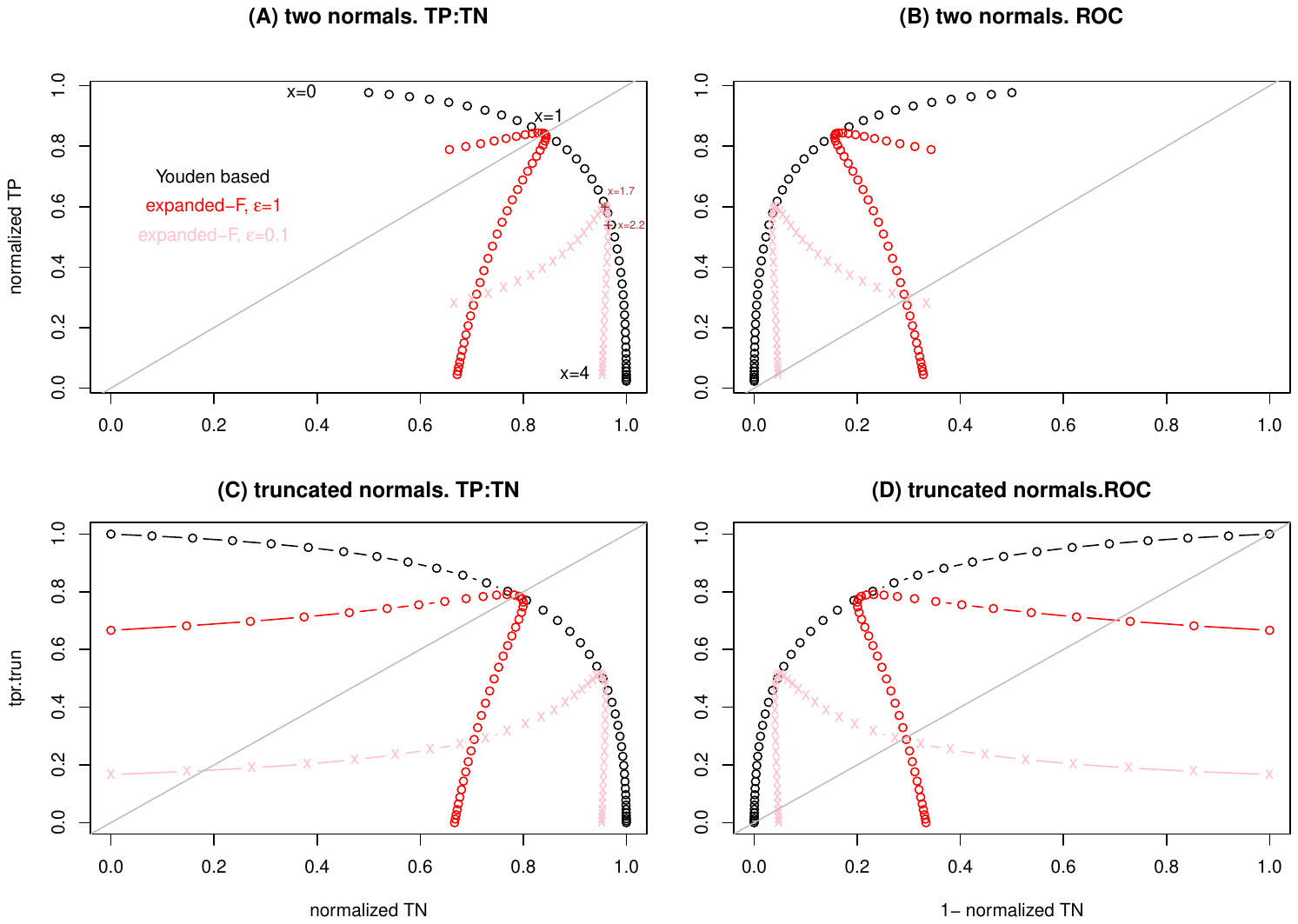}
\end{center}
\caption{
\label{fig4}
Normalized TN as $x$-axis and normalized TP as $y$-axis ((A) for two 
unit-variance normal distributions and (C) for two unit-variance truncated normal
distributions). For black dots, $x=TN/N_n, y=TP/N_p$, for red(pink) dots,
$x=TN/[0.5(N_n+N_{n,call})], y=TP/[0.5(N_p+N_{p,call})]$ in a balanced(imbalanced
with $\epsilon=0.1$) data. (B) and (D) are simple conversion of (A) and (C)
by using $x'=1-x$, making them ROC or ROC-like. For pink dots in (A), two points
indicate where the maximum of $y$ and maximum of $x$ are reached. 
}
\end{figure}

Fig.\ref{fig4}(A) illustrates what distinguish expanded-F score from Youden index.
The coordinate $(x,y)$ of a black dot is $x=TN/N_n$ (true negative rate, specificity),
$y=TP/N_p$ (true positive rate, sensitivity, recall), the two components in Youden index,
at a particular cutoff point $c$. That of a red dot is 
$x=2 \cdot TN/(N_n+N_{n,call})$, $y=2 \cdot TP/(N_p+N_{p,call})$,
the two components in expanded-F score, for balanced $\epsilon=0.5$ (pink dots
for an imbalanced situation with $\epsilon=0.1$). Since the dependence on
$\epsilon$ is through $N_{n,call}$ and $N_{p,call}$, not through $N_n$ and $N_p$,
the two components for Youden index (black dots) are the same even if $\epsilon$
is changed.

It can be seen that the maximum of either $x$ or $y$ for Youden index components
is reached at the boundary instead of interior, whereas the maximum of
both $x$ and $y$ for the two components of the expanded-F score is achieved
interiorly. At $\epsilon=0.1$ (pink dots), the $c$ value at the maximum $y$
point is slightly different from that at the maximum $x$.

The Fig.\ref{fig4}(C) is similar to Fig.\ref{fig4}(A) but generated
from the truncated normal distribution within the range of $c \in$  [0,4].
The Fig.\ref{fig4}(B) (D) are mirror image of The Fig.\ref{fig4}(A)(C)
by switching the direction of $x$-axis: these are the Receiver Operating 
Characteristic (ROC). For expanded-F, simply because its component (the $x$-axis)
is no longer a monotonic function of $c$, the resulting trajectory (red and pink
in \ref{fig4}(B)) fails the vertical line test, and can not be considered
as a $y=f(x)$ function. As a consequence, we can not use the area under curve (AUC)
if $x$ and $y$ are defined by the two components of expanded-F score.
In the next subsection, we will propose other ideas for AUC for expanded-F scores.

It can be seen from both Fig.\ref{fig1}(G) (red line) and Fig.\ref{fig4}(A) 
(pink line), that for the imbalanced situation of $\epsilon=0.1$, the drop 
from the turning point for normalized TN term is very slow.
In other words, the peak for the TN component is much weaker than
that for the TP component, for imbalanced data.
This observation is explained in Appendix \ref{Asec:TNpeak} analytically, 
that the derivative of $F'_2(c)$ (i.e., the second derivative of $F_2(c)$),
at $c_2$ in the $\epsilon \rightarrow 0$ limit, approaches zero.

\subsection*{On area underneath the expanded-F objective function}

\indent

Area under the curve of Receiver Operating Characteristic (AUC-ROC) has been widely
used to measure and compare the success of classifiers.  An AUC-ROC measures 
the average classification performance at all cutoff points $c$'s, not 
just that at the optimal point $c^*$.  A reason for doing so is that since the 
optimal point $c^*$ depends on which output is used, and different outputs 
(e.g. disease severity  and  disease mortality) may change the value of $c^*$, 
a single measure $J(c^*)$ is less robust than AUC-ROC, or some similar
proposals, such as an average over a range covering the optimal point.

Since AUC concept can not be applied directly to expanded-F, we need
alternatives for a robust measure of classification performance beyond
that at the optimal cutoff point $c^*$. Our consideration for choosing
a $x$-axis is to make sure  that it changes with $c$ monotonically, and that $x$ variable is
normalized within [0,1]. One reasonable choice is the predicted proportion
of positives defined in Eq.(\ref{eq-predP}), $P_{predicted}(+,c^*)$. 
The derivative of  $P_{predicted}(+,c^*)$ is:
\begin{equation}
\frac{d P_{predicted}(+,c^*)}{dc^*}= -\frac{\epsilon f(c^*-\mu)+ f(c^*)}{\epsilon+1} <0
\end{equation}
and because $P_{pred}(+, c^*=-\infty)=1$, $P_{pred}(+, c^*=\infty)=0$,
there is no interior peak as $c$ moves along, and $P_{predicted}(+,c^*)$
decreases with $c$ monotonically.

The second thing to reconsider is the $y$-axis. In ROC, the $x$ and $y$ are
two components of the Youden index that complement each other.
If we use a new $x$ variable which essentially plays a role of 
parameterization, i.e., to move through all possible value of $c$'s, 
then both components of expanded-F should be in the $y$-axis.
In a substantial departure from ROC, we simply use the expanded-F as the $y$-axis.
Our new AUC is then defined as (note that $P_{predicted}(+)$ and $c$ has
a one-to-one relationship, so $c=c(P_{predict}(+))$ ):
\begin{equation}
\label{eq-AF1}
A_F= \int_{0}^{1} F(c) |dP_{predicted}(+)|
= \int_{-\infty}^{\infty} F(c) \frac{\epsilon f_1(c)+ f_0(c)}{1+\epsilon} dc
\end{equation}
Since the $F(c)$ in Eq.(\ref{eq-AF1}) is positive and less than 1, 
and the integral is from 0 to 1, $A_F$ also lies within [0,1]. 

\begin{figure}[H]
\begin{center}
   \includegraphics[width=0.8\textwidth]{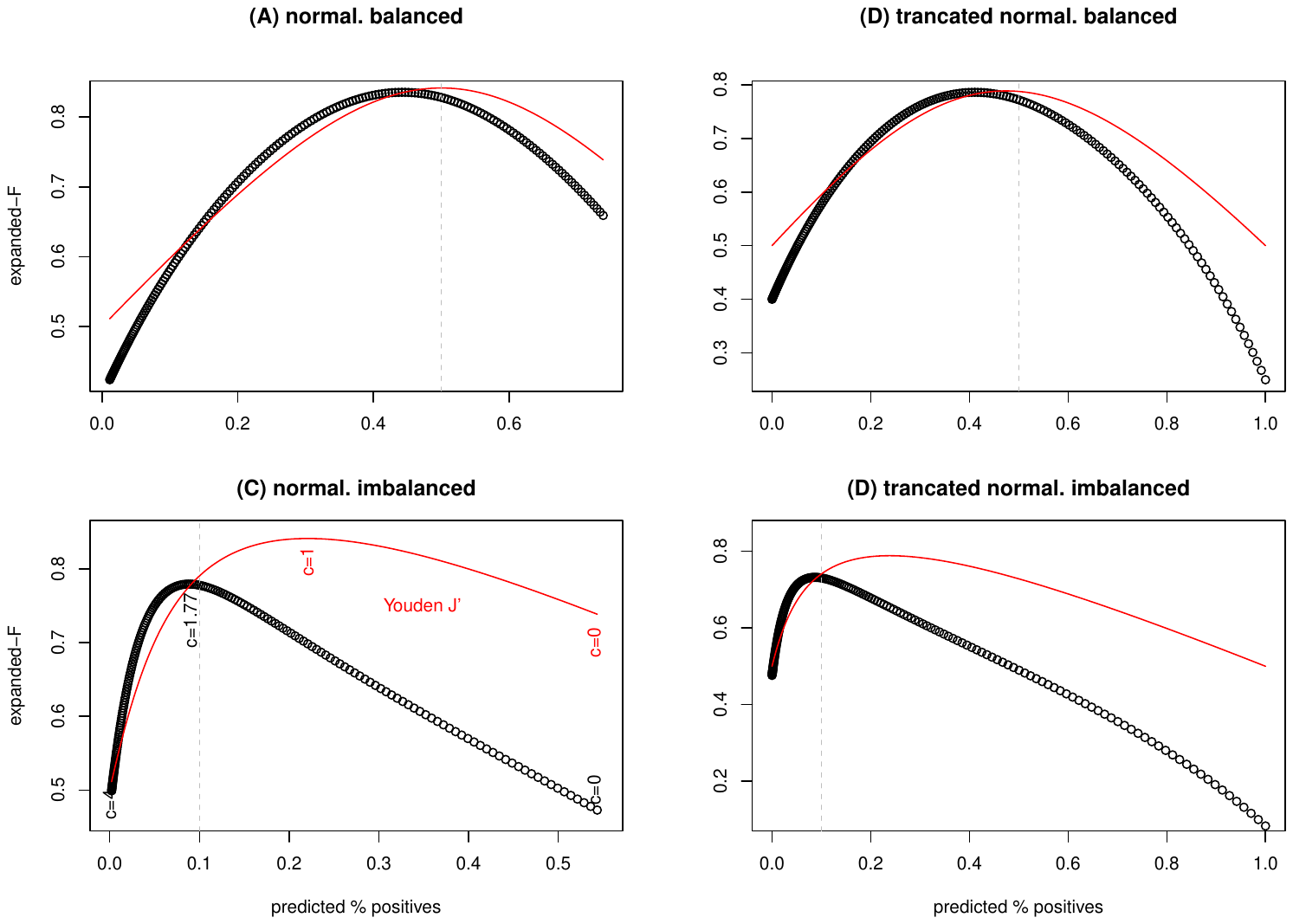}
\end{center}
\caption{
\label{fig5}
(A) For the situation of balanced data, (black) expanded-F($y$-axis) and (red) Youden index
as a function of predicted prevalence of positive samples ($x$-axis);
(C) For a situation of imbalanced data ($\epsilon = N_p/N_n=1/10$),
(black) expanded-F and (red) Youden index as a function of  predicted prevalence of
positive samples. The running parameter $c$ is indicated at the right-end and
at the peak position for each curve.
The (B) and (D) are similar to (A) and (C) for truncated normal distributions.
}
\end{figure}

Fig.\ref{fig5} shows the expanded-F as a function of predicted proportion of positives
for (A) balanced and (C) imbalanced dataset (black dots). As the cutoff point $c$ moves
from 0 to maximum, the movement in Fig.\ref{fig5} is from right to left. The red lines
The Fig.\ref{fig5}(B)(D) are similar plots for two truncated normal distributions. 

To simplify the notation, we use $p$ for $P_{predicted}(+)$, $\pi=\epsilon/(1+\epsilon)$
for the true proportion of positives, $t(p)$ for the proportion of true positives,
$p-t(p)$ for the proportion of false positives, $\pi-t(p)$ for proportion
of false negatives, and $(1-\pi) - (p-t(p))$ is the proportion of true negatives.
Eq.(\ref{eq-AF1}) can be rewritten as
\begin{equation}
A_F =\int_0^1 \left( \frac{t(p)}{\pi+p} +\frac{1-\pi-p+t(p)}{2(1-\pi-p-t(p))+\pi-t(p)+p-t(p)} \right) dp
 =\int_0^1 \left( \frac{t(p)}{\pi+p} +\frac{1-\pi-p+t(p)}{2-\pi-p} \right) dp
\end{equation}

In the worst scenario, the prediction of positives is a random chance,
and $TP/T_{p,call}=t(p)/p = \pi$. In this case, replace $t(p)$ with $p \pi$:
\begin{eqnarray} 
\label{eq-AF-min}
A_{F,min} &=&\int_0^1 \left( \frac{p \pi}{\pi+p} +\frac{1-\pi-p+p\pi}{2-\pi-p} \right) dp 
\nonumber \\
&=&\int_0^1 \left( \pi - \frac{\pi^2}{\pi+p} +(1-\pi) \left(1- \frac{1-\pi}{(1-\pi)+(1-p)} \right) \right) dp 
\nonumber \\
&=& 1- \pi^2 \log\frac{1+\pi}{\pi} - (1-\pi)^2 \log \frac{2-\pi}{1-\pi}
\end{eqnarray} 

In the best scenario, positives all have higher $c$ values than negatives. The integral
in $A_F$ would be split into two pieces ($t(p)=p$ when $p<\pi$ and $t(p)=\pi$ when $p>\pi$):
\begin{eqnarray}
\label{eq-AF-max}
A_{F,max}&=& 
\int_0^\pi \left( \frac{p}{\pi+p}+\frac{1-\pi}{2-\pi-p}\right)
+\int_\pi^1 \left( \frac{\pi}{\pi+p}+\frac{1-p}{2-\pi-p}\right) \nonumber \\
&=&\pi(1-\log(2))+(1-\pi)\log \frac{2-\pi}{2(1-\pi)}
+ \pi \log \frac{\pi+1}{2\pi} + (1-\pi) (1-\log(2)) \nonumber \\
&=& 1-2\log(2) +(1-\pi) \log\frac{2-\pi}{1-\pi} +\pi \log \frac{1+\pi}{\pi}
\end{eqnarray}

\begin{figure}[H]
\begin{center}
   \includegraphics[width=0.6\textwidth]{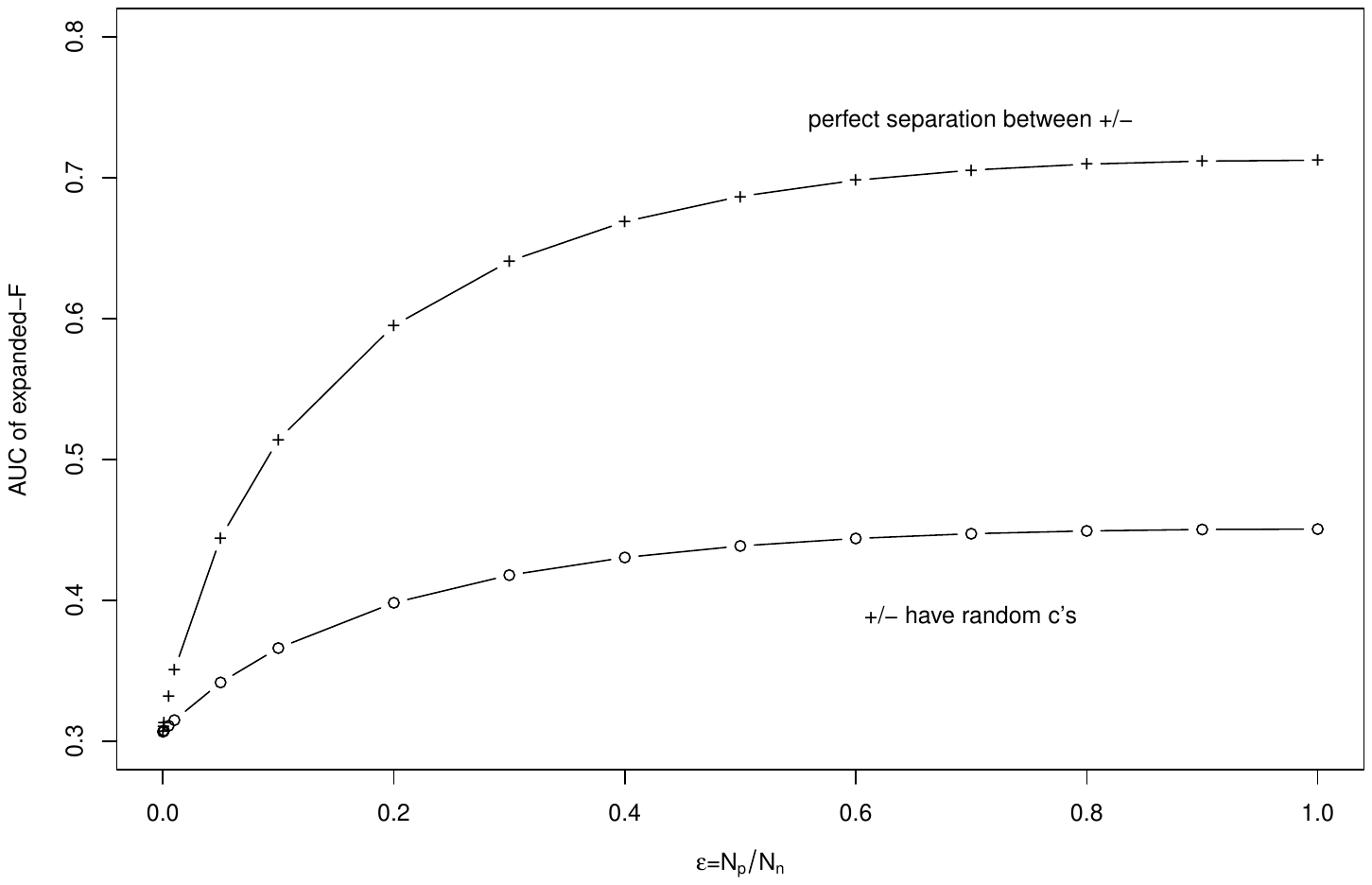}
\end{center}
\caption{
\label{fig6}
Minimum AUC (Eq.(\ref{eq-AF-min}) and maximum AUC (Eq.(\ref{eq-AF-max})),
for expanded-F as a function of predicted prevalence, as
a function of the measure of imbalance, $\epsilon=N_p/N_n$.
}
\end{figure}

Fig.\ref{fig6} shows the minimum (worse case scenario) and the maximum 
(best case scenario) AUC for expanded-F as a function of $\epsilon$,  
$A_F(\epsilon)$, according to Eq.(\ref{eq-AF-min}) and Eq.(\ref{eq-AF-max}).
The two curves reach their respective highest points at $\epsilon=1$, 
i.e., the situation of balanced data. 
At $\epsilon=1$, the worse $A_{F,min}(\pi=1/2)= 1- \log(3)/2\approx 0.45$,
and the best $A_{F,max}(\pi=1/2)= 1- \log(4/3) \approx 0.71 $.

\subsection*{Uncertainties in the maximum expanded-F score $F(c^*_F)$}

\indent

Both Youden index $J_m$ and expanded-F are functions of several parameters.
Since we fix the standard deviation of both $f_1$ and $f_0$ to be 1, and
the mean of $f_0$  to be zero, the only free parameter is $\mu$, the mean
of $f_1$. Any error in $\mu$ is propagated to error/uncertainty
in $J_m$ or expanded-F, and this propagation can be characterized by the delta method
$Var( h(\mu) ) \approx (d h(\mu)/d\mu)^2 Var(\mu) $ with the latter evaluated
at the estimated $\hat{\mu}$ \citep{oehlert,cox,schi,lai}.

The derivative of Youden index $J_m$ with respect to $\mu$ is:
\begin{equation}
\label{eq-dJdmu}
\frac{d J_m(c,\mu)}{d\mu} =
\frac{d}{d\mu} \left( \frac{-\Phi(c-\mu)}{2} \right) = \frac{f_1(c)}{2}
\end{equation}
then,
\begin{equation}
\left.  Var(J_m)\right|_{c=c^*=\mu/2} \approx \frac{f( \frac{\mu}{2})^2}{4} Var(\mu)
\end{equation}
The derivative of expanded-F with respect to $\mu$ is more complicated 
(for the derivation of this formula, see Appendix \ref{Asec:errorF}):
\begin{eqnarray}
\label{eq-dFdmu}
\frac{d F(c,\mu)}{d\mu} &=& \frac{d}{d\mu}
\left( \frac{ \epsilon(1-\Phi_1)}{1+2\epsilon -(\epsilon \Phi_1+\Phi_0)} +
\frac{\Phi_0}{1+\epsilon \Phi_1+\Phi_0} \right) \nonumber \\
&=& \epsilon f_1 \left(
  \frac{\epsilon +1- \Phi_0}{(1+2\epsilon -(\epsilon \Phi_1+\Phi_0))^2}
 +\frac{\Phi_0}{(1+\epsilon \Phi_1+\Phi_0)^2} \right)
\end{eqnarray}
and
\begin{equation}
\left.  Var(F(c)) \right|_{c=c^*} \approx
\left. \left( \frac{dF(c)}{d\mu} \right)^2 \right|_{c=c*} Var(\mu)
\end{equation}
Whether Eq.(\ref{eq-dFdmu}) evaluated at $c^*_F$  is smaller or  larger than Eq.(\ref{eq-dJdmu}) 
evaluated at $c^*_Y=\mu/2$ 
decides whether expanded-F score is more robust than 
Youden index concerning the peak value of the corresponding objective function.

We will show that in the extreme imbalance limit, $\epsilon \rightarrow 0$,
$dF(c)/d\mu$ at $c^*_F$ is smaller than $dJ_m(c)/d\mu$ at $c^*_Y$, thus favoring the
expanded-F over Youden. First, we show that the second term in Eq.(\ref{eq-dFdmu}) is
negligible compared to the first term in the $\epsilon \rightarrow 0$ limit (which also leads
to $c^* \rightarrow \infty$): 
\begin{equation}
\lim_{\epsilon \rightarrow 0} 
\frac{ \frac{\Phi_0(c^*)}{(1+\epsilon \Phi_1(c^*)+\Phi_0(c^*))^2}}{\frac{\epsilon+1\Phi_0(c^*)}{(1+2\epsilon -(\epsilon \Phi_1(c^*)+\Phi_0(c^*)))^2}}
\approx 
\lim_{c* \rightarrow \infty}
\frac{\frac{\Phi_0(c^*)}{(1+\Phi_0(c^*))^2}}{\frac{1-\Phi_0(c^*)}{(1-\Phi_0(c^*))^2}}
\rightarrow \frac{1-\Phi_0(c*)}{2^2}  \rightarrow 0 
\end{equation}
The ratio of $dF(c^*_F,\mu)/d\mu$ and $dJ_m(c^*_Y,\mu)/d\mu$ is approximately
(note that the formula Eq.(\ref{eq-useful2}) is used to replace $\epsilon$):
\begin{equation}
\lim_{\epsilon \rightarrow 0}
\frac{\epsilon f_1(c^*) \frac{1-\Phi_0(c^*)}{(1-\Phi_0(c^*))^2}}{ f(\mu/2)/2}
\approx 
\lim_{\epsilon \rightarrow 0} \frac{\frac{1-\Phi_0(c^*) \mu}{c^*} \frac{f_1(c^*)}{1-\Phi_0(c^*)}}{f(\mu/2)/2}
=
\lim_{c^* \rightarrow \infty} \frac{2\mu}{c^*} e^{ -\frac{(c^*-\mu)^2}{2} + \frac{\mu^2}{8}}
\rightarrow 0
\end{equation}
In other words, the variance used in delta-method for $F(c)$ can be much smaller
than that for Youden index, thus $F(c^*)$ is more robust against variation in the parameter.

\subsection*{Uncertainties in the expanded-F-based optimal cutoff point $c^*_F$}

\indent

For Youden index, in our simplified case, $c^*_Y=f_Y(\mu)=\mu/2$.
The derivative of $c^*_Y$ with respect to the parameter $\mu$ is simply 1/2.
For expanded-F, there is no analytic solution for $c^*_F=f_F(\mu)$, and
we rely on numerical run to obtain our conclusions.

\begin{figure}[H]
\begin{center}
   \includegraphics[width=0.6\textwidth]{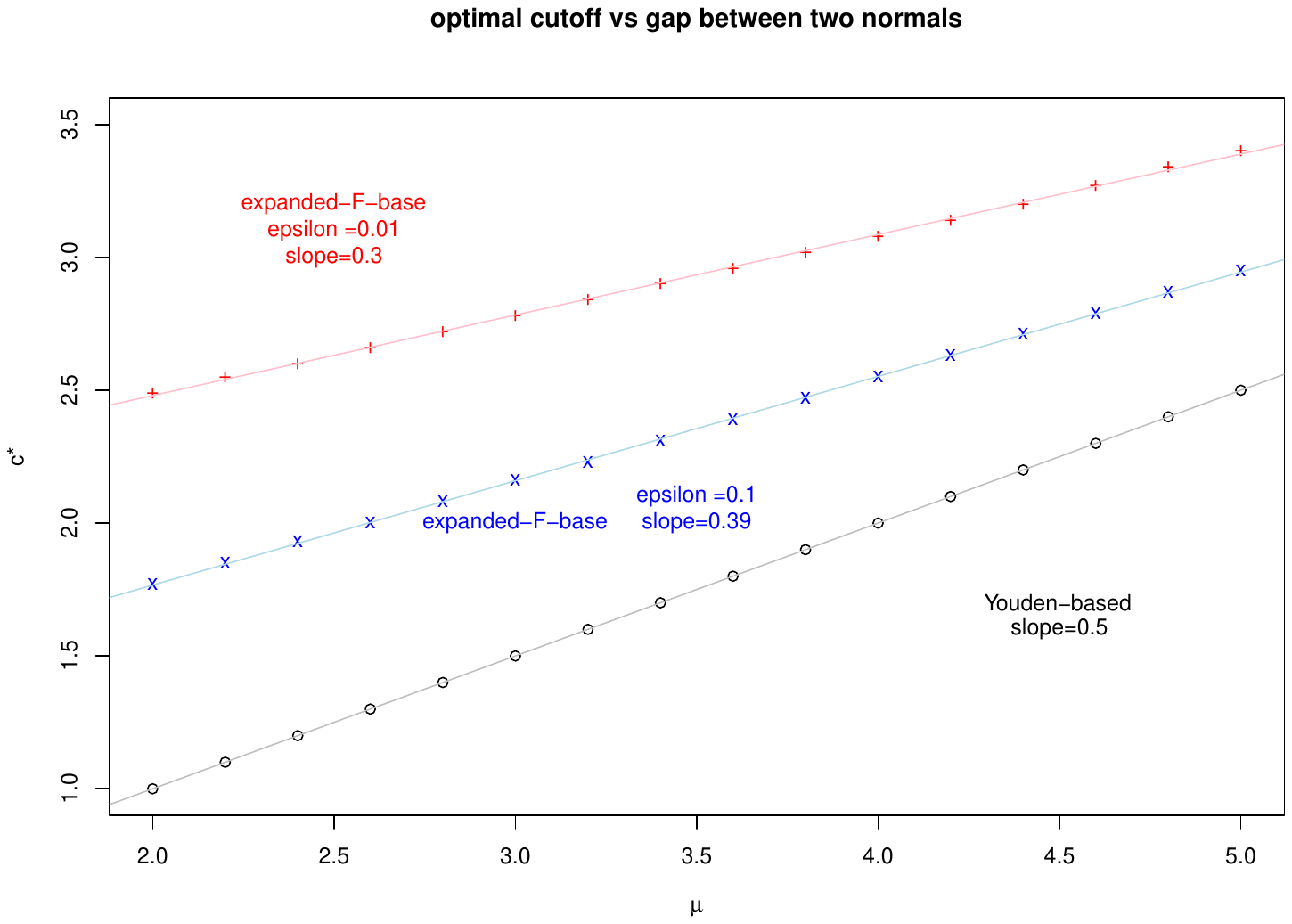}
\end{center}
\caption{
\label{fig7}
Youden index based optimal cutoff point $c^*_Y$ as a function of
$\mu$ (grey dots), the mean of the normal distribution for positive samples
(the mean of the normal distribution for negative samples is assumed to be zero,
and variance of both normal distributions are assumed to be 1). The
expanded-F based optimal cutoff points $c^*_F$, in the case of $\epsilon=0.1$
and $\epsilon=0.01$, as a function of $\mu$, are shown in blue and red dots.
Linear regression for $c^*_Y$ leads to slope 0.5, and those for $c^*_F$
are 0.39 (when $\epsilon=0.1$) and 0.3 (when $\epsilon=0.01$).
}
\end{figure}

Fig \ref{fig7} shows how $c^*_Y$ (grey) and $c^*_F$ (blue and red for $\epsilon=1/10$ and 
$\epsilon=1/100$) change with $\mu$.  It is apparent that in all three cases,
$c^*$ increases  linearly with $\mu$. In the Youden index case, the slope
is 0.5. For expanded-F cases, the slope is 0.39 when $\epsilon=0.1$ (blue)
and slope 0.3 when $\epsilon=0.01$ (red). These simple numeric runs proved that
expanded-F-based $c^*_F$ is more robust than the Youden-index-based $c^*_Y$,
as they propagate errors in $\mu$ less severely.

\begin{figure}[H]
\begin{center}
   \includegraphics[width=0.8\textwidth]{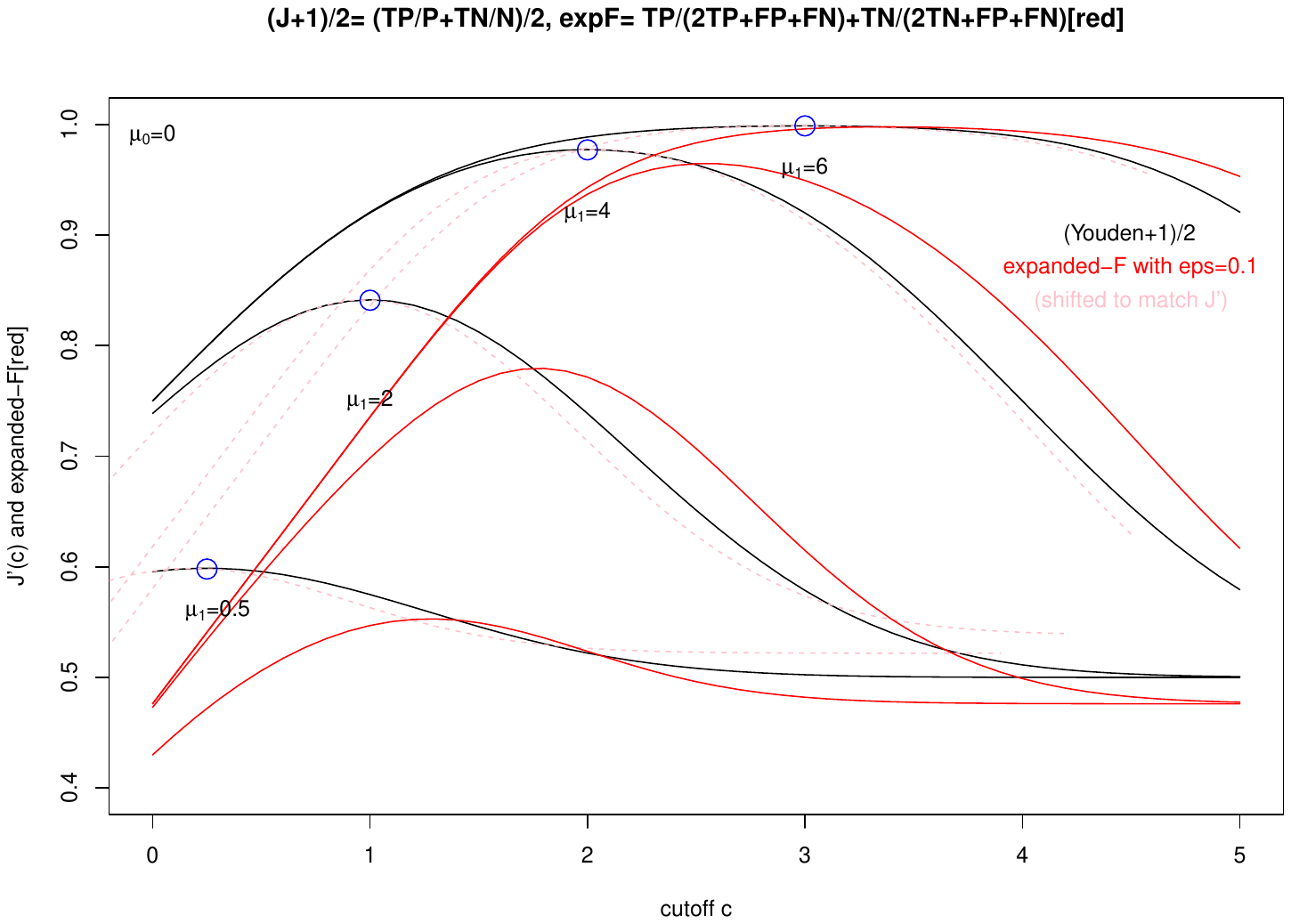}
\end{center}
\caption{
\label{fig8}
Four Youden index curves $J_m(c)$ with $\mu=$0.5, 2, 4, and 6 are shown in black
curves. Their peak positions are marked by blue circles. Four expanded-F's with 
the same $\mu$ values, with $\epsilon=0.1$, are shown in red lines. These red lines
are moved to match the four black lines with the same peak positions and same
peak heights (in dashed pink lines). In all cases, the pink lines have narrower
width compared to the black lines.
}
\end{figure}

Fig.\ref{fig8} shows several sets of Youden index $J_m$ when the mean of
the positives is $\mu$=0.5, 2, 4, and 6 (in black). The peak position or optimal cutoff
points $c^*$ are 0.25, 1, 2, and 3 (note that imbalance does not affect 
Youden index and Youden-index-based optimal cutoff points). On the same
plot, we also show the expanded-F with $\epsilon=0.1$ (9.09\% positives
and 90.9\% negatives) when the mean of $f_1$ is 0.5,2,4, and 6 (in red).

If we shift the expanded-F objective functions to match the peak and location
of the Youden objective functions (pink dash lines). It seems that peaks
from expanded-F may be slight narrow, thus a better (e.g.) 95\% confidence interval.
It provides an independent validation that $c^*_F$ value is more stable
than $c^*_Y$.

\section*{Discussions}

\indent

The $F$ index has been largely avoided in the determination of cutoff points,
partially due to the criticism that it only has one term focused on true positives.
We deal with this issue by using the expanded-F (Eq.(\ref{eq-F})) with two terms,
one for normalized true positives and another for normalized true negatives.
There are other potential criticisms on Eq.(\ref{eq-F}) also, for example, why
these two terms should have the equal weight. However, the same criticism can
be applied to Youden index Eq.(\ref{eq-J}) where the two terms also have the
equal weight. If for a special application where unequal weights are justified,
Eq.(\ref{eq-F}) can be easily modified and formula derived in this paper be updated.

We simplify the algebraic derivation in this paper by assuming two
normal distributions, one for positive samples and another for negative samples,
both having the same variance, and the distribution of negative samples to
be zero mean. The reason for this simplification is to present our
analytic results in a more readable form. It can be seen that even with
this simplification, many formula here are rather complicated. Our working
hypothesis is that none of our conclusions would be altered for two normal
distributions with unequal variances. Of course, this hypothesis needs
future validations.

The two-normal-distribution set up for our analytic calculation may
lead to certain artifacts. In particular, since a normal distribution
spans the range of $x$ in $(-\infty, \infty)$, we have a conclusion
that the optimal cutoff point $c^*_F \rightarrow \infty$ in the 
$\epsilon \rightarrow 0$ limit (Fig.\ref{fig2}). In reality, we do not
consider medical measures such as blood pressure would go to infinity, 
thus the range of $(-\infty, \infty)$ is not realistic.
For this reason, we present many figure results (Figs.\ref{fig1}, \ref{fig3},
\ref{fig4}, \ref{fig5}) in both the situations of two-normal-distribution and 
two-truncated-normal-distribution. Again, we believe our results would still
hold true when a more realistic truncated normal distribution is used.
Besides truncated normal distributions, it is also possible to use logistic
functions to transform a normally distributed variable to be within a limited
range.

There are several computer programs in determining the cutoff points
from data, e.g., {\sl OptimalCutpoint} \citep{lopez14}, {\sl GsymPoint} \citep{lopez17},
{\sl ThresholdROC} \citep{perez17}, {\sl cutpointr} \citep{thiele21}. Most of them are
Youden index based, thus directly related to ROC, making some ROC analysis
programs also useful in determining the cutoff points \citep{ROCR,pROC,precrec}.
Interestingly, {\sl OptimalCutpoint} and {\sl cutpointr} offer the option of
using Eq.(\ref{eq-K}) as an objective function to determine the cutoff point.
As pointed out in the current paper, we recommend expanded-F, Eq.(\ref{eq-F}),
over Eq.(\ref{eq-K}), because the optimal point of the latter may not
be reached in the interior of the $c$ space. The {\sl OptimalCutpoint}  also
offers an option of using $\chi^2$-statistic as the objective function.
This option might be justified but its discussion is beyond the scope of
this paper.

In conclusion, the statistical framework for the determination of cutoff 
points by maximizing an objective function is a best approach when 
experimental determinations of a cutoff point, and/or first-principle calculation 
of a cutoff point from basic knowledge of biology or physics, are 
unavailable \citep{wli-pre}.  For imbalanced data, there are multiple
problems in this procedure, and we propose a solution to solve these problems
by not using Youden index, and using the expanded-F objective function
instead.  Expanded-F function differs from Youden index only in
how the true positives and true negatives are normalized. Using two normal
distributions with different means to represent positive and
negative samples, and by using approximations under the condition of 
extreme imbalance, we provide a full picture of the optimal cutoff point
based on expanded-F, $c^*_F$, and discuss its advantages over the 
optimal cutoff point based on Youden index, $c^*_Y$.

\section*{Appendices} 

\appendix

\renewcommand{\thesection}{A.\arabic{section}}

\setcounter{equation}{0}
\renewcommand{\theequation}{\thesection.\arabic{equation}}

\setcounter{table}{0}
\renewcommand{\thetable}{A.\arabic{table}}

\indent

Besides the notations $f_0, f_1, \Phi_0,\Phi_1, r=f_0/f_1, \epsilon=N_p/N_n$
discussed in the main text, here we  define more notations to be used in
Appendices:
\begin{eqnarray}
 S_0(c) &\equiv& 1-\Phi_0(c) \nonumber \\
 S_1(c) &\equiv& 1-\Phi_1(c)= 1-\Phi(x-\mu) \nonumber \\
H(c) &\equiv& r(c) S_1(c) - S_0(c) \nonumber \\
B(c) &\equiv& r(c) (1+\epsilon \Phi_1(c)) - \epsilon \Phi_0(c) \nonumber \\
D(c) &\equiv& \epsilon (1 +S_1(c)) +S_0(c) \nonumber \\
E(c) &\equiv& 1+\Phi_0(c) + \epsilon \Phi_1(c)
\end{eqnarray}
It is straightforward to show these limits when $c$ goes to $\infty$ or $-\infty$:
\begin{eqnarray}
\label{eq-limit}
\lim_{c \rightarrow -\infty} S_0(c) =\lim_{c \rightarrow -\infty} S_1(c) =1 
&& 
\lim_{c \rightarrow \infty} S_0(c) = \lim_{c \rightarrow \infty} S_1(c) =0 \nonumber \\
\lim_{c \rightarrow -\infty} \Phi_0(c) =\lim_{c \rightarrow -\infty} \Phi_1(c) =0 
&& 
\lim_{c \rightarrow \infty} \Phi_0(c) = \lim_{c \rightarrow \infty} \Phi_1(c) =1 \nonumber \\
\lim_{c \rightarrow -\infty} r(c)=\infty && \lim_{c \rightarrow \infty} r(c)=0 \nonumber \\
\lim_{c \rightarrow -\infty} H(c)=\infty && \lim_{c \rightarrow \infty} H(c)=0  \nonumber \\
\lim_{c \rightarrow -\infty} B(c)=\infty && \lim_{c \rightarrow \infty} B(c)=-\epsilon  \nonumber \\
\lim_{c \rightarrow -\infty} D(c)=2\epsilon+1&& \lim_{c \rightarrow \infty} D(c)=\epsilon 
\nonumber \\
\lim_{c \rightarrow -\infty} E(c)=1&& \lim_{c \rightarrow \infty} E(c)=2+\epsilon 
\end{eqnarray}

\section{Ordering of three optimal points: of expanded-F ($c^*$),
and of  their two components ($c_1, c_2)$}
\label{Asec:threeC}

\indent

The derivative of expanded-F with respect to cutoff point $c$ in Eq.(\ref{eq-dFdc})
can be rewritten as:
\begin{eqnarray}
 F'(c) &=& F'_1(c) + F'_2(c) \nonumber \\
 F'_1(c) &=&  \frac{\epsilon f_1(c) (H(c)-\epsilon)}{D(c)^2} \nonumber \\
 F'_2(c) &=& \frac{f_1(c) B(c)}{E(c)^2}
\end{eqnarray}
The three optimal points $c^*, c_1, c_2$ are defined by:
\begin{equation}
F'(c^*)=0, \hspace{0.1in}
F'_1(c_1)=0, \hspace{0.1in}
F'_2(c_2)=0 .
\end{equation}
Since in the two extreme limits (note $f_1(c)$ and $D(c)^2$ are always positive):
\begin{eqnarray}
Sign( \lim_{c \rightarrow -\infty} F'_1(c)) &=&
Sign( \lim_{c \rightarrow -\infty} H(c)-\epsilon) = Sign( \infty)=1 \nonumber \\
Sign( \lim_{c \rightarrow \infty} F'_1(c)) &=&
Sign( \lim_{c \rightarrow \infty} H(c)-\epsilon) = Sign(-\epsilon)=-1 
\end{eqnarray}
$F'_1(c)$ changes sign from positive to negative, it must have at least one
zero solution $F'_1(c_1)=0$.  Similarly because $B(c)$ is a decreasing function 
from $\infty$ to $-\epsilon$, it is also guaranteed that there is 
one zero solution $F'_2(c_2)=0$.

In fact, if the derivatives of $H(c)-\epsilon$ and $B(c)$, the numerator
that control the sign of $F'_1(c)$ and $F'_2(c)$, are always negative,
these only cross zero line once, and the $c_1$, $c_2$ value is unique. 
Notice that 
\begin{equation}
\label{eq-drdc}
\frac{d r(c)}{dc}= \frac{d (f_0/f_1)}{dc}= 
-f_0/f_1^2 \cdot f_1 \cdot (-(c-\mu))+f_0 /f_1 (-c)= -\mu f_0/f_1= -\mu r(c),
\end{equation}
the derivative of $H(c)$ is already negative:
\begin{equation}
\label{eq-dHdc}
\frac{dH(c)}{dc}= -\mu rS_1 +rf_1 -f_0= -\mu rS_1 +\frac{f_0}{f_1}f_1 -f_0
= -\mu rS_1 < 0
\end{equation}
and the derivative of $B(c)$ is also always negative:
\begin{equation}
\frac{dB(c)}{dc}= -r\mu (1+\epsilon \Phi_1)+r \epsilon f_1  - \epsilon f_0
= -r\mu (1+\epsilon \Phi_1) < 0
\end{equation}

Since $F'_1(c)$, whose sign is controlled by $H(c)$, is a decreasing function,
For $c \le c_1$, we have (because $S_0>0$, $S_1<1$):
\begin{equation}
\epsilon \le H(c)= r(c)S_1(c)-S_0(c) < r(c) S_1(c) < r(c)
\end{equation}
then (because $\Phi_1>0, \Phi_0<1$):
\begin{equation}
B(c)=r(c)(1+\epsilon\Phi_1)- \epsilon \Phi_0 > r(c)-\epsilon \Phi_0 
>  r(c) -\epsilon > 0
\end{equation}
meaning that $F'_2(c < c_1)$ is positive, and $F'(c<c_1)=F'_1(c<c_1)+F'_2(c<c_1)$ 
is also positive. As both $F'_2(c)$ and $F'(c)$ are decreasing functions
of $c$, their zero points are not in the range of $c<c_1$, and must be
in the range of $c> c_1$, i.e., $ c_2 > c_1$ and $c^* > c_1 $.

As for the relationship between $c_2$ and $c^*$, we focus on $c \ge c_2$. At $c=c_2$,
$F'(c_2)=F'_1(c_2)+F'_2(c_2)= F'_1(c_2)+0 < 0$ because $F'_1(c)$ is a decreasing function
of $c$ and it has already passed zero at $c_1 < c_2$. Combining the above arguments,
we have:
\begin{equation}
c_1 < c^* < c_2 .
\end{equation}

\section{Approximation of Mills' ratio and its applications}
\label{Asec:mills}

\indent

The Mills' ratio (1-cdf)/pdf for normal distribution can be approximated by 
(\citep{mills,gordon,lee,gasull}) the following formula in the $c \rightarrow \infty$
limit:
\begin{equation}
\label{eq-mills}
\frac{1-\Phi(c)}{f(c)}= \frac{S(c)}{f(c)} \approx \frac{1}{c} +O(c^{-3})
\end{equation}
Numerical run shows that for the range of, e.g., $c \in [5, 8]$,
the inverse Mills' ratio vs. $c$ follows an approximate straight line parallel
but slightly above the $y=x$ line. It means that the $1/c$ in Eq.(\ref{eq-mills})
slightly over-estimates the Mills' ratio. Nevertheless, Eq.(\ref{eq-mills}) is
an important device to convert between pdf and cdf (or 1-cdf) in formulae.

Continue to apply Eq.(\ref{eq-mills}) approximation,  $H(c)$ can be written as:
\begin{equation}
\label{eq-H}
H(c)= f_0(c)\left(\frac{S_1(c)}{f_1(c)}-\frac{S_0(c)}{f_0(c)} \right)
\approx f_0(c) \left( \frac{1}{c-\mu}- \frac{1}{c}\right)
= \frac{f_0(c) \mu}{c(c-\mu)}
\end{equation}
At $c_1$, $H(c_1)=\epsilon$, and in an extreme imbalance limit, $c_1 \gg \mu$,
we have 
\begin{equation}
\label{eq-useful1}
 f_0(c_1) \mu \approx c_1^2 \epsilon
\end{equation}
This expression, admittedly only in an approximation in the large $c$ limit
in the situation of extreme imbalance, connects four different quantities: 
the optimal cutoff point $c_1$ (which is very close $c^*$ in high
imbalance), measure of imbalance $\epsilon=N_p/N_n$, the gap 
between the peaks of  two normal distributions $\mu$,
and pdf of the first normal distribution at the optimal cutoff point $f_0(c_1)$,
Using the pdf-to-cdf conversion from Eq.(\ref{eq-mills}),
we can derive another version of Eq.(\ref{eq-useful1}):
\begin{equation}
\label{eq-useful2}
S_0(c_1) c_1 \cdot \mu \approx c_1^2 \epsilon
\end{equation}

Another application is the ratio of two Mills' ratios:
\begin{equation}
\label{eq-ratioM}
\frac{S_0/f_0}{S_1/f_1} \approx \frac{c-\mu}{c}
\end{equation}

This approximation can also be used to prove that $S_0(c^*)\approx S_0(c_1)$
in the limit of $\delta = c_*-c_0 \rightarrow 0$:
\begin{equation}
\label{eq-S-cstar-c1}
0 \le \log \frac{S_0(c_1)}{S_0(c^*)} = -\int_{c_1}^{c*} \frac{S'_0(t)}{S_0(t)}dt
=  \int_{c_1}^{c*} \frac{f_0(t)}{S_0(t)}dt
\approx \int_{c_1}^{c_1+\delta} t dt =\frac{2c\delta +\delta^2}{2} \rightarrow 0,
\end{equation}
Therefore, $S_0(c_1)/S_0(c^*) \rightarrow 1$.

\section{Proof of convergence of $c^*$ and $c_1$ in the extreme imbalance limit}
\label{Asec:proof}
\indent

By the definition of $c^*$, i.e., $F'_1(c^*)+F'_2(c^*)=0$,
we also have:
\begin{equation}
\label{eq-H-cstar}
H(c^*)=\epsilon - \frac{B(c^*) D(c^*)^2}{\epsilon E(c^*)^2} .
\end{equation}
Since $H(c_1)=\epsilon$, we can write:
\begin{equation}
\frac{H(c^*)-H(c_1)}{\epsilon} = - \frac{B(c^*) D(c^*)^2}{\epsilon^2 E(c^*)^2}
\end{equation}
In the $\epsilon \rightarrow 0$ limit, $c^*  \rightarrow \infty$, using
the limits for $B, D, E$  in Eq.(\ref{eq-limit}):
\begin{equation}
\lim_{c^* \rightarrow \infty, \epsilon \rightarrow 0} 
\frac{H(c^*)-H(c_1)}{\epsilon}  \rightarrow 
\lim_{\epsilon \rightarrow 0} \frac{-\epsilon \epsilon^2}{\epsilon^2 (2+\epsilon)^2} \rightarrow 0
\end{equation}
Although the height of $H(c)$ at $c^*$ and $c_1$ are close enough,
it is still not enough to prove that the zero-crossing points are close enough.
For that we need to show that the downward slope of $H(c)$ is large enough
(Eq.(\ref{eq-dHdc} and Eq.(\ref{eq-ratioM}) are used):
\begin{equation}
\frac{dH(c)/dc}{H(c)}\approx \frac{-\mu r(c) S_1(c)}{r(c) S_1(c) - S_0(c)}
= \frac{-\mu}{1- (S_0/f_0)/(S_1/f_1)} \approx \frac{-\mu}{1- \frac{c-\mu}{c}}
= -c \rightarrow \infty
\end{equation}
A more formal proof can be:
\begin{equation}
0 \leftarrow \log \frac{H(c_1)}{H(c^*)}= -\int_{c_1}^{c*} \frac{H'(t)}{H(t)}dt
\approx \int_{c_1}^{c*} t dt = \frac{c*^2}{2} - \frac{c_1^2}{2}
= \frac{(c^*+c_1)(c^*-c_1)}{2}
\end{equation}
which implies $c^*-c_1 \rightarrow 0$.

\section{Estimation of the difference of $c^*$ and $c_1$ in the extreme imbalance limit}
\label{Asec:estimate}

\indent

Define the difference between the zero point for $F'=F'_1+F'_2$, $c^*$,
and that for $F'_1$, $c_1$, as $\delta=c^*-c_1 >0$. We can Taylor
expand the function $H(c)$ around $c_1$ (note $H(c_1)-\epsilon=0$,
and the derivative of $dH(c)/dc$ can be found in Eq.(\ref{eq-dHdc})):
\begin{equation}
H(c^*) \approx H(c_1)+ H'(c_1) (c^*-c_1)= \epsilon -\mu r(c_1) S_1(c_1) \delta
\end{equation}

Compare the above equation with Eq.(\ref{eq-H-cstar}), we have:
\begin{equation}
\delta \approx \frac{B(c^*) D(c^*)^2}{\epsilon \mu r(c_1) S_1(c_1) E(c^*)^2}
\end{equation}
We convert all terms evaluated at $c^*$ to those at $c_1$ in $\epsilon \rightarrow 0$,
$c_1, c^* \rightarrow \infty$ limit (using Eq.(\ref{eq-notation2}, Eq.(\ref{eq-useful2}),
Eq.(\ref{eq-S-cstar-c1})):
approximations:
\begin{eqnarray}
\frac{B(c^*)}{r(c_1)} &=& \frac{r(c^*)}{r(c_1)}(1+\epsilon \Phi_1(c^*))-\epsilon \Phi_0(c^*))
\rightarrow \frac{e^{\mu^2/2-\mu c^*}}{e^{\mu^2/2-\mu c_1}}  = e^{\mu(c_1-c^*)} \rightarrow 1
\nonumber \\
\frac{D(c^*)}{S_0(c_1)} &=& \frac{S_0(c^*)}{S_0(c_1)} +\frac{\epsilon}{S_0(c_1)} (1+S_1(c^*) )\approx S_0(c_1) 
\nonumber 
\le \frac{S_0(c^*)}{S_0(c_1)} + \frac{2\epsilon}{S_0(c_1)} \rightarrow 1
\end{eqnarray}
plus $E(c^*)^2 \approx 2^2=4$ and $\epsilon$ is linked with other variables at
$c_1$ as $\epsilon\approx f_0(c_1)\mu/c_1^2$ (see the second line in Eq.(\ref{eq-slope2})
and Appendix \ref{Asec:mills}),
we have (Mills' ratio approximation is used again and we assume $c_1 \gg \mu)$:
\begin{equation}
\label{eq-delta}
\delta \approx \frac{r(c_1) S_0(c_1)^2 }{\frac{f_0(c_1)\mu}{c_1^2} \cdot \mu r(c_1) S_1(c_1) 4}
\approx \frac{ \frac{f_0(c_1)^2}{c_1^2} }{4 \mu^2\frac{ f_0(c_1)}{c_1^2} \cdot \frac{f_1(c_1)}{c_1-\mu}}
= \frac{c_1-\mu}{4\mu^2} e^{\frac{\mu^2}{2}-\mu c_1}
\approx \frac{c_1}{4\mu^2} e^{\frac{\mu^2}{2}-\mu c_1}
\end{equation}
Eq.(\ref{eq-delta}) is consistent with the conclusion from Appendix \ref{Asec:proof}
because as $c_1 \rightarrow \infty$, the exponential term approaching zero faster
than the $c_1$ term approaching infinity, and their product approaches zero.

The fast convergence between $c_1$ and $c^*$ is confirmed by a numerical simulation
result in Table \ref{table1}:

\begin{table}[H]
\begin{center}
\begin{tabular}{cccc}
\hline
$\epsilon$ & $c_1$ & $c^*$ & $\delta=c^*-c_1$ \\
\hline
0.1 & 1.726528 & 1.772151 & 0.045623 \\
0.01 & 2.473513 & 2.485721 & 0.012208 \\
0.001 & 3.116921 & 3.120567 & 0.003645 \\
$10^{-4}$ & 3.684329 & 3.685599 & 0.001270 \\
$10^{-6}$ & 4.661171 & 4.661384 & 0.000212 \\
\hline
\end{tabular}
\end{center}
\caption{ \label{table1}
}
\end{table}

\section{Much slower decay from the normalized TN peak in imbalanced data}
\label{Asec:TNpeak}

\indent

At near the peak of a function, the slope of the function turns from a positive value
to zero, then to negative. For a sharper peak, this turn of slope is very rapid,
whereas for a weak peak, the turn is slow. The speed at which the slope changes
is determined by the second derivative. For $F'_2(c)$, the normalized TN term in
expanded-F, the second derivative at the optimal point $c_2$, in the limit of
$\epsilon \rightarrow 0$,  is
(note that $B(c_2)=0$, and Eq.(\ref{eq-drdc}) is used):
\begin{eqnarray}
F"_2(c_2)&=& \left. \frac{d}{dc} \frac{f_1(c)B(c)}{E(c)^2}\right|_{c=c_2}
=\frac{f'_1(c_2)B(c_2)}{E(c_2)^2}
-2 \frac{f_1(c_2)B(c_2)E'(c_2)}{E(c_2)^3}
+ \frac{f_1(c_2) B'(c_2)}{E(c_2)^2} \nonumber \\
&=&\frac{f_1(c_2)}{E(c_2)^2}
( -\mu r(c_2) (1+\epsilon \Phi_1(c_2))
+r(c_2) \epsilon f_1(c_2)
-\epsilon f_0(c_2) ) \nonumber \\
&\rightarrow& -\frac{\mu}{4} f_0(c_2) \rightarrow 0
\end{eqnarray}
In other words, the decay from the peak for the $F_2(c)$ at $c >c_2$
can be very slow in the extreme imbalance limit.

\section{Propagation of error on  height of expanded-F}
\label{Asec:errorF}

\indent

Expanded-F objective function in this paper has one parameter $\mu >0$, the
mean of the normal distribution for positives. An uncertainty in $\mu$ is
propagated to expanded-F (at its peak point), which can be estimated by the
delta-method. Let's first rewrite $F(c,\mu)$ in the notations introduced
in the Appendix \ref{Asec:threeC}:
\begin{equation}
F(c,\mu) = \frac{\epsilon S_1(c,\mu)}{D(c,\mu)} +\frac{\Phi_0(c)}{E(c,\mu)}
\end{equation}
Its derivative with respect to $\mu$ is through both $c^*$ and $\mu$:
\begin{eqnarray}
\left.  \frac{dF(c,\mu)}{d\mu} \right|_{c=c^*}&= & 
\left.  \frac{\partial F(c,\mu)}{\partial c}\right|_{c=c^*} 
\left.  \frac{d c}{d\mu}\right|_{c=c^*}
+ 
\left. \frac{\partial F(c,\mu)}{\partial \mu}\right|_{c=c^*} \nonumber \\
&=& 0 \cdot \frac{d c^*}{d\mu} -\frac{\epsilon S_1}{D^2} (\epsilon f_1)
+\frac{\epsilon f_1}{D^2} (\epsilon +\epsilon S_1+S_0)
-\frac{\Phi_0}{E^2} (-\epsilon f_1) \nonumber \\
&=& \epsilon f_1(c^*) \left( \frac{\epsilon +S_0(c^*)}{D(c^*)^2} +\frac{\Phi_0(c^*)}{E(c^*)^2}
\right)
\end{eqnarray}

\end{document}